\documentclass[10pt,leqno]{amsart}
\usepackage{graphicx}
\usepackage{indentfirst,csquotes}
\usepackage{booktabs}
\usepackage[indentafter]{titlesec}
\titleformat{name=\section}{}{\thetitle.}{0.8em}{\centering\scshape}
\titleformat{name=\subsection}[runin]{}{\thetitle.}{0.5em}{\bfseries}[.]
\titleformat{name=\subsubsection}[runin]{}{\thetitle.}{0.5em}{\itshape}[.]
\titleformat{name=\paragraph,numberless}[runin]{}{}{0em}{}[.]
\titlespacing{\paragraph}{0em}{0em}{0.5em}
\titleformat{name=\subparagraph,numberless}[runin]{}{}{0em}{}[.]
\titlespacing{\subparagraph}{0em}{0em}{0.5em}
\usepackage{lipsum}

\usepackage{amssymb,amsthm,amsmath}
\usepackage{xcolor,paralist,hyperref,titlesec,fancyhdr,etoolbox}
\usepackage[all]{xy}
\theoremstyle{definition}
\newtheorem{definition}{Definition}[]

\theoremstyle{plain}
\newtheorem{theorem}[definition]{Theorem}

\newtheorem{lemma}[definition]{Lemma}
\newtheorem{proposition}[definition]{Proposition}

\renewenvironment{proof}{\noindent\textsc{Proof.}\quad}{\qed}
\hypersetup{ colorlinks=true, linkcolor=black, filecolor=black, urlcolor=black }

\newcommand\ZZ{\mathop{}\!\mathbb{Z}}
\newcommand\QQ{\mathop{}\!\mathbb{Q}}
\newcommand\CC{\mathop{}\!\mathbb{C}}
\newcommand\RR{\mathop{}\!\mathbb{R}}
\newcommand\PP{\mathop{}\!\mathbb{P}}
\newcommand\OO{\mathop{}\!\mathcal{O}}

\newcommand\FS{\mathop{}\!\mathrm{FS}}
\newcommand\Spec{\mathop{}\!\mathrm{spec}}
\newcommand\ii{\mathop{}\!\sqrt{-1}}
\newcommand\LB{\mathop{}\!\mathcal{L}}
\newcommand\FB{\mathop{}\!\mathcal{F}}
\newcommand\XX{\mathop{}\!\mathcal{X}}
\newcommand\covol{\mathop{}\!\mathrm{covol}}
\newcommand\vol{\mathop{}\!\mathrm{vol}}
\newcommand\Res{\mathop{}\!\mathrm{res}}
\newcommand\rank{\mathop{}\!\mathrm{rank}}
\begin{document}
\title{The Critical Phase of Arithmetic Partition Functions}%%%%%%%%%%%%
\author{Zhiyuan LIU, Ziyang ZHU}
\date{\today}
\address{Zhiyuan LIU. Department of Mathematics, Universit\'{e} Libre de Bruxelles, Brussels, Belgium}
\email{zhiyuan.liu@ulb.be}
\address{Ziyang ZHU. School of Mathematical Sciences, Capital Normal University, Beijing, China}
\email{zhuziyang@cnu.edu.cn}
\maketitle

\let\thefootnote\relax

\begin{abstract}
We study the thermodynamic limits of arithmetic partition functions associated with tensor powers of an ample Hermitian line bundle on an arithmetic variety. We introduce the arithmetic energy exponent, which coincides with twice the asymptotic maximal slope and governs both the asymptotic behavior of the partition functions and the exponential growth rate of the concentration thresholds. For projective spaces equipped with rescaled Fubini-Study metrics, we explicitly determine the energy gap and establish a precise asymptotic formula of order $k^{n/2}(\log k)^{n/2+1}$ for the logarithm of the partition function in the critical regime.
\end{abstract} %%%%%%%%%

\bigskip

\section{Introduction}\label{s1}
Let $\XX$ be an arithmetic variety over $\Spec(\ZZ)$, that is, $\XX$ is an integral, regular, projective, flat scheme over $\Spec(\ZZ)$ of finite type with generic fiber $X$ is smooth over $\Spec(\QQ)$. Let $\eta$ be a volume form on the $n$-dimensional complex manifold $X(\CC)$. For an ample line bundle with a smooth Hermitian metric $(\LB,h)$ on $\XX$, consider the free $\ZZ$-modules $\Lambda_k:=H^0(\XX,\LB^{\otimes k})$, $k\geq1$, which become Euclidean lattices if they are equipped with $L^2$-metrics
\[q_k(s):=\|s\|_{L^2}^2=\int_{X(\CC)}|s|_{h^{\otimes k}}^2\eta,\quad s\in\Lambda_k.\]
The quadratic forms $q_k$ play the role of Hamiltonian on lattices. By analogy with the Gibbs canonical ensemble model in \cite[Section 2]{Zhu2026}, repeated copies of the phase space are analogized here to the space of global sections of tensor powers of an ample line bundle. Since $N_k:=\rank_{\ZZ}H^0(\XX,\LB^{\otimes k})=O(k^n)$, by the asymptotic Riemann-Roch formula, one can study the thermodynamic limit of the partition functions
\[\theta_k(\beta):=\sum_{s\in\Lambda_k}e^{-\beta q_k(s)},\quad\beta>0\]
of the Gaussian distribution $e^{-\beta q_k}$ on $\Lambda_k$. Here $\beta$ is the inverse temperature. This model also admits a natural spectral-geometric interpretation. Indeed, the partition functions $\theta_k(\beta)$ can be realized as heat traces of the Laplace operators on the flat tori associated with the dual Euclidean lattices of $\Lambda_k$, see \cite[Chapter 4]{Zelditch2017}.

The main phenomenon we found in this paper is that the asymptotic behavior of $\theta_k(\beta)$ may change due to an arithmetic quantity of $\Lambda_k$. To spell more details, define
\[\Delta_k:=\inf_{0\neq s\in\Lambda_k}q_k(s),\]
which measures the energy gap of the Hamiltonian. Unless otherwise stated, the limit as $k\to\infty$ in this paper is restricted to $\{k\geq1:\Lambda_k\neq0\}$.

\begin{theorem}\label{p1}
The limit
\[\lim_{k\to\infty}\Delta_k^{-1/k}\]
always exists and it is independent of the choice of the volume form $\eta$ (see Proposition \ref{p5}). If we denote this limit by $e^{\gamma(\LB,h)}\in(0,\infty)$, then the asymptotic behavior of $\theta_k(\beta)$ is described as follows:
\begin{itemize}
\item If $e^{\gamma(\LB,h)}\in(1,\infty)$, then $\log\theta_k(\beta)\to\infty$ and
    \[\liminf_{k\to\infty}\frac{\log\theta_k(\beta)}{k}\geq\frac{\gamma(\LB,h)}{2}>0.\]

\item if $e^{\gamma(\LB,h)}\in(0,1)$, then $\log\theta_k(\beta)\to0$ uniformly for $\beta\geq\beta_0>0$.

\item If $e^{\gamma(\LB,h)}=1$, then $\log\theta_k(\beta)=O(k^n\log k)$. In particular,
\[\lim_{k\to\infty}\frac{\log\theta_k(\beta)}{k^{n+1}}=0\]
uniformly for $\beta\geq\beta_0>0$.
\end{itemize}
\end{theorem}

The quantity $\gamma(\LB,h)$ is called the arithmetic energy exponent, it is an arithmetic invariant of $(\XX,\LB,h)$. Moreover, it is closely related to the asymptotic maximal slope introduced and studied by Chen \cite{Chen2008, Chen2010}. More precisely, Proposition \ref{p8} shows that our
invariant coincides with twice the asymptotic maximal slope. While Chen's approach is based on the theory of slopes and filtrations, we obtain
this invariant through the asymptotics of the lowest nonzero energy and provide a thermodynamic interpretation of it.

In Section \ref{s4}, we compute the arithmetic energy exponent and the expansion for $\log\theta_k(\beta)$ in the case $(\PP_{\ZZ}^n,\OO(1),(n+1)h_{\FS})$, where $h_{\FS}$ is the Fubini-Study metric on $\OO(1)$.

\begin{theorem}
For $(\PP_{\ZZ}^n,\OO(1),h_{\FS})$, the arithmetic energy exponent is $\gamma(\OO(1),h_{\FS})=\log(n+1)$. Moreover, under the rescaled metric $h'=(n+1)h_{\FS}$, the partition function has the asymptotic expansion
\[\log\theta_{k}(\beta)=\frac{V_nn^{n/2+1}}{2(n+2)(n+1)^{(n+1)/2}}k^{n/2}(\log k)^{n/2+1}+O((k\log k)^{n/2}),\]
where $V_n$ is the volume of an Euclidean uniball in $\RR^{n+1}$.
\end{theorem}

There is another thermodynamic significance of $\gamma(\LB,h)$. If we equip the $\Lambda_k$ with a Gibbs measure $\theta_k(\beta)^{-1}e^{-\beta q_k(s)}$, then the probability of choosing zero section is $\theta_k(\beta)^{-1}$. The results in Theorem \ref{p1} is saying that, if $\gamma(\LB,h)\geq0$, then the system is away from the ground state under the thermodynamic limit, whereas the system is freezing at the ground state if $\gamma(\LB,h)<0$. Let $p\in(0,1)$ be a real number. For $k\geq1$, let $\beta_{k,p}$ be an inverse temperature such that $\theta_k(\beta_{k,p})=p^{-1}$. Clearly this specific temperature depends on $k$ and we show that the growth of $\beta_{k,p}$ with respect to $k$ is exponentially with the exponential rate precisely the $\gamma(\LB,h)$.

\begin{theorem}\label{p2}
$\lim_{k\to\infty}(\beta_{k,p})^{1/k}=e^{\gamma(\LB,h)}$.
\end{theorem}

{\bf{Acknowledgements \& AI Statements}.} All ideas originate from the authors, and the authors write the entire paper (specifically, LIU is mainly responsible for geometric estimation, and ZHU is mainly responsible for physical ideas and algebraic geometry). Beyond polishing the text, AI (ChatGPT 6 Plus) assisted the authors in organizing the computations and also identified valuable references. The authors take full responsibility for this paper.

\section{Arithmetic Energy Exponent and Partition Function}\label{s2}

In this section we prove Theorem \ref{p1}.

\subsection{Existence of the Limit}\label{s2.1}
Recall that the $L^{\infty}$-norm of a global section $s\in H^0(\XX,\LB^{\otimes k})$ is defined by
\[\|s\|_{L^{\infty}}^2:=\sup_{x\in X(\CC)}|s|^2_{h^{\otimes k}}(x).\]
The following comparison between $L^{\infty}$-norm and $L^2$-metric is a typical result in geometric analysis.
\begin{lemma}\label{p3}
For $k\geq1$ and $s\in H^0(\XX,\LB^{\otimes k})$, we have
\[k^{-n}\|s\|^2_{L^{\infty}}\lesssim\|s\|_{L^2}^2\lesssim\|s\|_{L^{\infty}}^2.\]
\end{lemma}
\begin{proof}
First of all,
\[\|s\|_{L^2}^2=\int_{X(\CC)}|s|^2_{h^{\otimes k}}\eta\leq\vol_\eta(X(\CC))\cdot\|s\|^2_{L^\infty},\]
this proves the right-hand-side part of the inequality. For the other part, regard $s$ as a holomorphic section in $H^0(X(\CC),\LB_{\CC}^{\otimes k})$. Since $X(\CC)$ is a compact manifold, $\|s\|_{L^{\infty}}^2=\sup_{x}|s|_{h^{\otimes k}}^2(x)$ can be achieved at some point $x_0\in X(\CC)$. Pick a ball $B_{r_k}(x_0)$ centered at $x_0$ with radius $r_k=k^{-1/2}$, suppose $z=(z_1,\cdots,z_n)$ is a local holomorphic coordinate at $x_0$. For a local trivialization of $\LB_{\CC}$, choose a local holomorphic frame $e$ such that $|e|_h^2=h(e,e)=e^{-\phi(z)}$ and $\phi(0)=0$, $\phi(z)=O(|z|^2)$. Write the section $s$ locally as $s=fe^{\otimes k}$, where $f$ is a holomorphic function on $B_{r_k}(x_0)$. Note that $|f|^2$ is subharmonic, the mean value inequality gives
\begin{align*}
\|s\|^2_{L^\infty}=|f(0)|^2&\lesssim\frac{1}{r_k^{2n}}\int_{B_{r_k}(x_0)}|f|^2dV\\
&\lesssim k^n\int_{B_{r_k}(x_0)}|f|^2e^{-k\phi}dV\\
&\leq k^n\int_{X(\CC)}|s|^2_{h^{\otimes k}}\eta=k^n\|s\|_{L^2}^2.
\end{align*}
This proves the left-hand-side inequality.
\end{proof}

The following estimate is given by the properties of the height function.

\begin{lemma}\label{p4}
There exists a constant $C>0$ such that for every $0\neq s\in\Lambda_k=H^0(\XX,\LB^{\otimes k})$, there holds
\[\|s\|_{L^{\infty}}\geq e^{-Ck}.\]
Consequently, let $a_k:=\min_{0\neq s\in\Lambda_k}\|s\|_{L^{\infty}}$, then
\[\gamma(\LB,h)=2\sup_{k\geq1}\left(-\frac{\log a_k}{k}\right)<\infty.\]
\end{lemma}
\begin{proof}
Let $\FB$ be a very ample line bundle on $\XX$. At the generic fiber, $\FB_{\QQ}$ is very ample and hence induces a closed embedding $i:X\hookrightarrow\PP_{\QQ}^N$, such that $i^*\OO(1)\cong\FB_{\QQ}$. Let $\pi:\PP_{\QQ}^N\to\PP_{\QQ}^n$ be a linear projection given by a suitable choice of $n+1$ rational linear forms on $\PP_{\QQ}^N$ which has no common zero on $X$. Define $f:=\pi\circ i$, it is easy to see $f^*\OO(1)\cong\FB_{\QQ}$.

We claim that $f$ is finite and surjective. Indeed, $f$ is quasi-finite because, if there is a positive dimensional projective subvariety $Z$ lies in some fiber, then the restriction $f|_Z$ is constant, so $\FB_{\QQ}|_Z\cong\OO_Z$ is ample, a contradiction. Now the properness of $f$ implies that $f$ is finite. Note that $f(X)\hookrightarrow\PP_{\QQ}^n$ is a closed embedding of equi-dimensional varieties, we obtain $f(X)=\PP_{\QQ}^n$, because $\PP_{\QQ}^n$ is irreducible.

Define a set
\[T:=\big\{[1:\zeta_1:\cdots:\zeta_n]:\zeta_i\text{ is a root of unity}\big\}\subseteq\PP_{\QQ}^n(\overline{\QQ}).\]
We know that $T$ is Zariski dense and the height function $h_{\OO(1)}$ on $\PP_{\QQ}^n(\overline{\QQ})$ is trivial on $T$ \cite[Section B.2]{HindrySilverman2000}. Consider $D:=f^{-1}(T)\subseteq X(\overline{\QQ})$, we show $D$ is Zariski dense and the height function $h_{\FB}$ on $X(\overline{\QQ})$ is finite on $D$ uniformly.

In fact, if the Zariski closure $\overline{D}$ of $D$ is a proper subset of $X$, then $f(\overline{D})$ is closed because $f$ is finite. Moreover, since
\[\dim(f(\overline{D}))\leq\dim(\overline{D})<\dim(X)=\dim(\PP_{\QQ}^n),\]
we conclude $f(\overline{D})$ is a proper closed subset of $\PP_{\QQ}^n$. But $f(D)=T\subseteq f(\overline{D})$, which means $T$ is not dense, a contradiction. To prove the finiteness of $h_{\FB}|_D$, note that $f^*\OO(1)\cong\FB_{\QQ}$, the Weil height machine \cite[Theorem B.3.2]{HindrySilverman2000} gives
\[h_{\FB}|_D=h_{\OO(1)}\circ f|_D+O(1)=O(1)\quad\text{and}\quad h_{\LB}|_D\leq mh_{\FB}|_D+O(1)=O(1),\]
where $m$ is a sufficiently large positive integer such that $\FB_{\QQ}^{\otimes m}\otimes\LB_{\QQ}^{-1}$ is ample (note that the height function with respect to an ample line bundle has a uniform lower bound on all algebraic points, see \cite[Theorem B.3.2(e)]{HindrySilverman2000}).

Let $0\neq s\in\Lambda_k$, one can find an algebraic point $P\in D$ such that $s(P)\neq0$, because $D$ is dense. Write $P:\Spec(F)\to X$ for some finite extension $F/\QQ$. Since $\XX$ is proper over $\ZZ$, one can extend the morphism $P$ to $\overline{P}:\Spec(\OO_F)\to\XX$ uniquely. Now one can compute the height function $h_{\LB}$ explicitly by using the Arakelov degree of $(\LB^{\otimes k},h^{\otimes k})$ and the global section $s$:
\[h_{\LB}(P)=\frac{1}{[F:\QQ]}\widehat{\deg}(\overline{P}^*(\LB,h))=\frac{1}{k[F:\QQ]}\widehat{\deg}(\overline{P}^*(\LB^{\otimes k},h^{\otimes k})),\]
where
\[\widehat{\deg}(\overline{P}^*(\LB^{\otimes k},h^{\otimes k}))=\log\#\left(\overline{P}^*\LB^{\otimes k}\big/s(P)\OO_F\right)-\sum_{\sigma:F\hookrightarrow\CC}\log|s(P^{\sigma})|_{h^{\otimes k}}.\]
Since $s$ is global, the log term is nonnegative. Therefore,
\[\widehat{\deg}(\overline{P}^*(\LB^{\otimes k},h^{\otimes k}))\geq-\sum_{\sigma:F\hookrightarrow\CC}\log|s(P^{\sigma})|_{h^{\otimes k}}\geq-[F:\QQ]\log\|s\|_{L^{\infty}}.\]

One can immediately obtain $h_{\LB}(P)\geq-\frac{1}{k}\log\|s\|_{L^{\infty}}$. Since $h_{\LB}|_D\leq C$ for some constant $C$, we have $\|s\|_{L^{\infty}}\geq e^{-Ck}$.
\end{proof}

Now one can prove the first part of Theorem \ref{p1}.

\begin{proposition}\label{p5}
The limit
\[\lim_{k\to\infty}\Delta_k^{-1/k}=e^{\gamma(\LB,h)}\in(0,\infty)\]
exists and is independent of $\eta$.
\end{proposition}
\begin{proof}
By Lemma \ref{p3} we have $k^{-n}a_k^2\lesssim\Delta_k\lesssim a_k^2$, this shows that
\[\lim_{k\to\infty}\Delta_k^{1/k}=\lim_{k\to\infty}a_k^{2/k}=\lim_{k\to\infty}e^{2\frac{\log a_k}{k}}.\]
Note that $a_{k+l}\leq a_ka_l$, by Fekete's lemma \cite{Fekete1923},
\[\lim_{k\to\infty}\frac{\log a_k}{k}=\inf_{k}\frac{\log a_k}{k}=-\frac{\gamma(\LB,h)}{2}.\]
By Lemma \ref{p4}, $\Delta_k^{-1/k}$ converges to $e^{\gamma(\LB,h)}$, which is a finite number in $(0,\infty)$.
\end{proof}

\subsection{Asymptotic Behavior of the Partition Function}\label{s2.2}

To prove the remaining part of Theorem \ref{p1}, on needs the following estimate of counting points in a ball. This counting is actually the invariant $\widehat{h}_{\mathrm{Ar}}^0$ in \cite[Section 3.1.1]{Bost2020} and \cite[Section 4.3]{Bost2021}.

\begin{lemma}\label{p6}
Let $R>0$. Denote $\widehat{h}_{\mathrm{Ar},k}^0(R):=\log\#\{s\in\Lambda_k:\|s\|_{L^2}\leq R\}$, then
\[\widehat{h}_{\mathrm{Ar},k}^0(R)\leq N_k\log\left(1+\frac{2R}{\sqrt{\Delta_k}}\right).\]
\end{lemma}
\begin{proof}
Note that the balls centered at lattice points with radius $\sqrt{\Delta_k}/2$ are disjoint. Therefore, for $R>0$,
\[\bigsqcup_{s\in B_R(0)\cap\Lambda_k}B_{\sqrt{\Delta_k}/2}(s)\subseteq B_{R+\sqrt{\Delta_k}/2}(0).\]
By comparing the volume on both side, we have
\[\#\{s\in\Lambda_k:\|s\|_{L^2}\leq R\}\leq\left(1+\frac{2R}{\sqrt{\Delta_k}}\right)^{N_k}.\]
\end{proof}

\begin{proposition}\label{p7}
Denote $\widehat{h}_{\mathrm{Sup},k}^0(R):=\log\#\{s\in\Lambda_k:\|s\|_{L^{\infty}}\leq R\}$, then for $R>0$, we have
\[\left|\widehat{h}_{\mathrm{Ar},k}^0(R)-\widehat{h}_{\mathrm{Sup},k}^0(R)\right|\lesssim k^n\log k.\]
\end{proposition}
\begin{proof}
Let $(E,\|\cdot\|)$ be a normed lattice of rank $N$. For $r,t>0$, let $m:=\lfloor 2t\rfloor+1$. Partition the lattice points in $B_{tr}(0)$ into residue classes modulo $mE$. Within each class, fix an element $v_0$, so the map $v\mapsto(v-v_0)/m$ is injective into $B_r(0)$, because $\|(v-v_0)/m\|\leq2tr/m<r$. Since there are at most $m^N$ residue classes,
\[\#(E\cap B_{tr}(0))\leq m^N\#(E\cap B_r(0))\leq(1+2t)^N\#(E\cap B_r(0)).\]

According to Lemma \ref{p3}, there is a constant $C$ such that
\[\{s:\|s\|_{L^2}\leq R\}\subseteq\{s:\|s\|_{L^{\infty}}\leq CRk^{n/2}\}.\]
By the inequality above, for sufficiently large $k$,
\begin{align*}
\log\#\{s:\|s\|_{L^2}\leq R\}&\leq\log\#\{s:\|s\|_{L^{\infty}}\leq CRk^{n/2}\}\\
&\leq\log\#\{s:\|s\|_{L^{\infty}}\leq R\}+N_k\log(1+2Ck^{n/2}).
\end{align*}
Since $N_k=O(k^n)$, we obtain
\[\widehat{h}_{\mathrm{Ar},k}^0(R)\leq\widehat{h}_{\mathrm{Sup},k}^0(R)+O(k^n\log k).\]

Conversely, the inequality $\|s\|_{L^2}\lesssim\|s\|_{L^{\infty}}$ implies
\[\{s:\|s\|_{L^{\infty}}\leq R\}\subseteq\{s:\|s\|_{L^2}\leq C'R\}\]
for some constant $C'$. The same argument indicates
\[\widehat{h}_{\mathrm{Sup},k}^0(R)\leq\widehat{h}_{\mathrm{Ar},k}^0(R)+O(k^n).\]
Combining the two inequalities we obtain the desired result.
\end{proof}

As the end of this section, we finish the proof of Theorem \ref{p1}.

\begin{proof}
If $e^{\gamma}\in(1,\infty)$, it is easy to show
\[\log\theta_k(\beta)\geq\frac{1}{2}\log\frac{\pi}{\beta\Delta_k}.\]
So for every $\beta>0$,
\[\liminf_{k\to\infty}\frac{\log\theta_k(\beta)}{k}\geq\frac{\gamma}{2}>0.\]
In particular, $\theta_k(\beta)\to\infty$.

Suppose $e^{\gamma}\in(0,1)$. Choose $t$ such that $e^{\gamma}<t<1$, then $\Delta_k\geq t^{-k}$ for all sufficiently large $k$. Since $q_k(s)\geq\Delta_k$ for every nonzero $s\in\Lambda_k$, we have
\[\theta_k(\beta)-1=\sum_{0\neq s\in\Lambda_k}e^{-\beta q_k(s)}\leq e^{-\beta\Delta_k/2}\theta_k(\beta/2).\]
Applying Lemma \ref{p6} by letting $R=\sqrt{\pi/\beta}$, and according to \cite[Theorem 3.1.1]{Bost2020}, one has
\[\log\theta_k(\beta)\leq N_k\log\left(1+2\sqrt{\frac{\pi}{\beta\Delta_k}}\right)+\frac{N_k}{2}\log N_k-\log\left(1-\frac{1}{2\pi}\right).\]
Hence, note that $N_k=O(k^n)$, we obtain, uniformly for $\beta\geq\beta_0>0$,
\[\log(\theta_k(\beta)-1)\leq-\frac{\beta_0}{2}t^{-k}+O(k^n\log k)\to-\infty,\quad k\to\infty.\]

Finally, assume $e^{\gamma}=1$. By Lemma \ref{p3} and Proposition \ref{p5}, $\Delta_k\gtrsim k^{-n}$. the same arguments as above shows for $\beta\geq\beta_0>0$, we have $\log\theta_k(\beta)\lesssim k^n\log k$. This completes the proof.
\end{proof}

\section{The Thermodynamic Limits}\label{s3}
In this section, we connect number theory with thermodynamics and provide the research significance of $\theta_k(\beta)$ and $\gamma(\LB,h)$ in these two contexts.
\subsection{Maximal Slope and Arithmetic Volume}\label{s3.1}
For a Euclidean lattice $(E,q)$, define the maximal arithmetic slope \cite[Section 5.2]{Chen2008} as
\[\widehat{\mu}_{\max}(E,q):=\sup_{0\neq F\subseteq E}\frac{-\log\covol(F,q|_F)}{\rank(F)},\]
where $F$ runs through all nonzero sublattices of $E$.

\begin{proposition}\label{p8}
We have
\[\gamma(\LB,h)=2\lim_{k\to\infty}\frac{\widehat{\mu}_{\max}(\Lambda_k,q_k)}{k}.\]
\end{proposition}
\begin{proof}
Let $s$ be an element in $\Lambda_k$ such that $\|s\|_{L^2}^2=\Delta_k$, then the sublattice $s\ZZ\subseteq\Lambda_k$ has slope $-\frac{1}{2}\log\Delta_k$. Hence, $\widehat{\mu}_{\max}(\Lambda_k)\geq-\frac{1}{2}\log\Delta_k$. Conversely, let $0\neq\Lambda'\subseteq\Lambda_k$ be a sublattice of rank $r\leq N_k$. By Minkowski's theorem \cite[Chapter III]{Cassels1959},
\[\lambda_1(\Lambda')\leq\sqrt{r}\covol(\Lambda')^{1/r},\]
where $\lambda_1(\Lambda')$ is the length of a shortest nonzero element in $\Lambda'$. Since $\lambda_1(\Lambda')\geq\sqrt{\Delta_k}$, we have
\[\covol(\Lambda')\geq\left(\frac{\Delta_k}{r}\right)^{r/2}.\]
Hence,
\[-\frac{1}{r}\log\covol(\Lambda')\leq-\frac{1}{2}\log\Delta_k+\frac{1}{2}\log N_k.\]
Taking the supremum over all nonzero sublattices $\Lambda'$ yields
\[\widehat{\mu}_{\max}(\Lambda_k)\leq-\frac{1}{2}\log\Delta_k+\frac{1}{2}\log N_k.\]
Since $N_k=O(k^n)$, we have $\log N_k/k\to0$. Therefore, by Proposition \ref{p5},
\[\lim_{k\to\infty}\frac{\widehat{\mu}_{\max}(\Lambda_k)}{k}=-\frac{1}{2}\lim_{k\to\infty}\frac{\log\Delta_k}{k}=\frac{\gamma(\LB,h)}{2}.\]
This completes the proof.
\end{proof}

This proposition identifies $\gamma(\LB,h)$ with twice the asymptotic maximal slope, see \cite[Section 5.2, Remark 5.6]{Chen2008}.

Recall that in \cite{Moriwaki2009}, one can define the arithmetic volume as follows
\[\widehat{\vol}(\LB,h):=\lim_{k\to\infty}\frac{(n+1)!\widehat{h}_{\mathrm{Sup},k}^0(1)}{k^{n+1}}.\]
This limit always exists by \cite[Theorem 5.2]{Chen2008}. The relationship between partition functions and arithmetic volumes was established by Hajli \cite[Theorem 4.1]{Hajli2023}. In our thermodynamic setting, this relationship provides an arithmetic interpretation of the limiting free energy. We give a direct proof.

\begin{proposition}\label{p9}
For every fixed $\beta>0$, we have
\[\lim_{k\to\infty}\frac{\log\theta_k(\beta)}{k^{n+1}}=\frac{\widehat{\vol}(\LB,h)}{(n+1)!}.\]
\end{proposition}
\begin{proof}
By \cite[Theorem 3.1.1]{Bost2020} and Proposition \ref{p7},
\[\log\theta_k(\beta)=\widehat{h}_{\mathrm{Ar},k}^0(1)+O(k^n\log k)=\widehat{h}_{\mathrm{Sup},k}^0(1)+O(k^n\log k).\]
\end{proof}

One can view
\[F_k(\beta):=-\frac{1}{\beta}\frac{\log\theta_k(\beta)}{k^{n+1}}\]
as a modification of the (thermodynamical limit) free energy. More recently, Hajli \cite[Theorems 5.7 and 7.1]{Hajli2026} further developed the theory of arithmetic theta invariants and related them to arithmetic equilibrium measures. While these results describe the leading-order asymptotic behavior at the scale $k^{n+1}$, we are also interested in the finer asymptotic behavior of $\log\theta_k(\beta)$ when the arithmetic volume vanishes, particularly in the critical case $\gamma(\LB,h)=0$. See Theorem \ref{p15} for an example.

\begin{proposition}\label{p10}
The modified internal energy
\[U_k(\beta):=-\frac{1}{k^{n+1}}\frac{d}{d\beta}\log\theta_k(\beta)\]
satisfies
\[0\leq U_k(\beta)\lesssim\frac{1}{\beta k}.\]
\end{proposition}
\begin{proof}
By termwise differentiation,
\[-\frac{d}{d\beta}\log\theta_k(\beta)=\frac{\sum_{s\in\Lambda_k}q_k(s)e^{-\beta q_k(s)}}{\theta_k(\beta)}\geq 0.\]
On the other hand, the Poisson summation formula gives
\[\theta_k(\beta)=\covol(\Lambda_k)^{-1}\left(\frac{\pi}{\beta}\right)^{N_k/2}\theta_{\Lambda_k^{\vee}}\left(\frac{\pi^2}{\beta}\right).\]
Taking logarithms and differentiating with respect to $\beta$, we have
\[-\frac{d}{d\beta}\log\theta_k(\beta)=\frac{N_k}{2\beta}+\frac{\pi^2}{\beta^2}\frac{\theta_{\Lambda_k^{\vee}}'(\pi^2/\beta)}{\theta_{\Lambda_k^{\vee}}(\pi^2/\beta)}\leq\frac{N_k}{2\beta},\]
since $\theta_{\Lambda_k^\vee}'(t)\le 0$
for all $t>0$. Hence,
\[0\leq U_k(\beta)\leq\frac{N_k}{2\beta k^{n+1}}.\]
Note that $N_k=O(k^n)$, we obtain the inequality.
\end{proof}

From a thermodynamic point of view, $\gamma(\LB,h)$ characterizes the exponential scale of the energy gap, while the arithmetic volume determines the limiting free energy. The modified free energy $F_k(\beta)$ and the modified internal energy $U_k(\beta)$ satisfy the fundamental thermodynamic relation
\[U_k(\beta)=\frac{d}{d\beta}(\beta F_k(\beta)).\]
Moreover,
\[\frac{dU_k(\beta)}{d\beta}=-\frac{1}{k^{n+1}}\left(\langle q_k^2\rangle_{\beta}-\langle q_k\rangle_{\beta}^2\right)<0,\]
where $\langle\cdot\rangle_{\beta}$ denotes the expectation with respect to the Gibbs distribution $\theta_k(\beta)^{-1}e^{-\beta q_k}$. Thus, the internal energy is strictly decreasing and the corresponding heat capacity is strictly positive. Proposition \ref{p10} further shows that the modified internal energy vanishes in the thermodynamic limit, whereas Proposition \ref{p9} indicates that the limiting free energy may remain nonzero, depending on the arithmetic volume of $(\LB,h)$. In particular, if we define the modified entropy by
\[S_k(\beta):=\beta(U_k(\beta)-F_k(\beta)),\]
then we have
\[\lim_{k\to\infty}S_k(\beta)=\frac{\widehat{\vol}(L,h)}{(n+1)!}.\]
Hence, the arithmetic volume can be interpreted, up to a normalization factor, as the thermodynamic limit of the entropy of the associated canonical ensemble.

\subsection{The Concentration Threshold}\label{s3.3}
We equip $\Lambda_k$ with a probability
\[\PP_{k,\beta}(s)=\frac{e^{-\beta q_k(s)}}{\theta_k(\beta)},\quad s\in\Lambda_k,\]
which is called a canonical ensemble. In particular, the probability of choosing the zero section is
\[\PP_{k,\beta}(s=0)=\frac{1}{\theta_k(\beta)}.\]
We see that if the inverse temperature $\beta\to\infty$, then $\frac{1}{\theta_k(\beta)}\to1$. That is to say, a randomly picked section is high likely to be the zero section in the low-temperature environment. Conversely, in the high-temperature environment $\beta\to0$, we have $\frac{1}{\theta_k(\beta)}\to0$.

For a fixed probability $p\in(0,1)$, we are interested in a definite inverse temperature $\beta_{k,p}$ such that $\PP_{k,\beta_{k,p}}(s=0)$ is precisely $p$. This $\beta_{k,p}$ is called the $p$-concentration threshold.

\begin{theorem}\label{p12}
Let $p\in(0,1)$. For $k\geq1$, let $\beta_{k,p}>0$ such that
\[\PP_{k,\beta_{k,p}}(s=0)=\frac{1}{\theta_k(\beta_{k,p})}=p.\]
Then,
\[\pi p^2e^{2\widehat{\mu}_{\max}(\Lambda_k)}\leq\beta_{k,p}\leq\left(\log\frac{4^{N_k}}{1-p}\right)e^{2\widehat{\mu}_{\max}(\Lambda_k)}.\]
Consequently,
\[\lim_{k\to\infty}(\beta_{k,p})^{1/k}=e^{\gamma(\LB,h)}.\]
\end{theorem}
\begin{proof}
First, let us prove the lower bound. Let $0\neq\Lambda'\subseteq\Lambda_k$ be a sublattice of rank $r$. By the Poisson summation formula,
\[\frac{1}{p}=\theta_k(\beta_{k,p})\geq\theta_{\Lambda'}(\beta_{k,p})=\frac{(\pi/\beta_{k,p})^{r/2}}{\covol(\Lambda')}\theta_{\Lambda'^{\vee}}\left(\frac{\pi^2}{\beta_{k,p}}\right)\geq\frac{(\pi/\beta_{k,p})^{r/2}}{\covol(\Lambda')}.\]
Thus, $\beta_{k,p}\geq\pi p^{2/r}\covol(\Lambda')^{-2/r}$. Taking the supremum over all nonzero sublattices $\Lambda'\subseteq\Lambda_k$, note that $0<p<1$ and $r\geq1$, we obtain $\beta_{k,p}\geq\pi p^2e^{2\widehat{\mu}_{\max}(\Lambda_k)}$.

Next, we show the upper bound. For each integer $j\geq0$, define
\[A_j:=\{s\in\Lambda_k:j\Delta_k\leq q_k(s)<(j+1)\Delta_k\},\]
then we have
\[\theta_k(\beta)-1=\sum_{j\geq1}\sum_{s\in A_j}e^{-\beta q_k(s)}\leq\sum_{j\geq1}\#A_je^{-\beta\Delta_kj}.\]
By Lemma \ref{p6},
\[\#A_j\leq\#\{s\in\Lambda_k:q_k(s)\leq(j+1)\Delta_k\}\leq(1+2\sqrt{j+1})^N\leq 4^{jN},\]
so
\[\theta_k(\beta)-1\leq\sum_{j\geq1}e^{-(\beta\Delta_k-N\log4)j}.\]
Furthermore, in the proof of Proposition \ref{p8} we show $\widehat{\mu}_{\max}(\Lambda_k)\geq-\frac{1}{2}\log\Delta_k$, which means $\Delta_k\geq e^{-2\widehat{\mu}_{\max}(\Lambda_k)}$, so
\[\left(\log\frac{4^N}{1-p}\right)e^{2\widehat{\mu}_{\max}(\Lambda_k)}\Delta_k-N\log4\geq\log\frac{1}{1-p},\]
hence
\[\theta_k\left(\left(\log\frac{4^N}{1-p}\right)e^{2\widehat{\mu}_{\max}(\Lambda_k)}\right)\leq1+\sum_{j\geq1}(1-p)^j=1+\frac{1-p}{p}=\frac{1}{p}=\theta_k(\beta_{k,p}).\]
This implies
$\beta_{k,p}\leq\left(\log\frac{4^N}{1-p}\right)e^{2\widehat{\mu}_{\max}(\Lambda_k)}$, because $\theta_k$ is decreasing.

Now the limit is immediately followed by Proposition \ref{p8}. This also proves Theorem \ref{p2}.
\end{proof}

The concentration threshold $\beta_{k,p}$ is closely related to the smoothing parameter of the dual lattice, see \cite{RegevStephensDavidowitz2024}. The estimates in Theorem \ref{p12} suffice to determine its exponential growth rate without invoking the reverse Minkowski theorem.

\subsection{The Epstein $\zeta$ Function}\label{s3.2}
According to the standard theory of Mellin transformation, for $k\geq1$, the integral
\[Z_k(s):=\frac{1}{\Gamma(s)}\int_0^{\infty}\beta^{s-1}(\theta_k(\beta)-1)d\beta\]
converges in $\Re(s)>N_k/2$, which means in this region,
\[Z_k(s)=\sum_{0\neq v\in\Lambda_k}q_k(v)^{-s},\]
this is the well-known Epstein $\zeta$ function \cite{Epstein1903}. It admits a functional equation, given by the Poisson summation formula:
\[\Xi_{\Lambda_k}(s)=\covol(\Lambda_k)^{-1}\Xi_{\Lambda_k^{\vee}}\left(\frac{N_k}{2}-s\right),\]
where $\Xi_{\Lambda_k}:=\pi^{-s}\Gamma(s)Z_k(s)$. Now $Z_k(s)$ can be extended to the whole complex plane meromorphically, with a simple pole $s=N_k/2$, whose residue is
\[R_k:=\Res_{s=N_k/2}Z_k(s)=\frac{\pi^{N_k/2}}{\Gamma(N_k/2)\covol(\Lambda_k)}.\]
\begin{proposition}\label{p11}
Assume that the Chern form $c_1(\LB_{\CC},h)\geq0$, we have
\[\lim_{k\to\infty}\frac{(n+1)!}{k^{n+1}}\log R_k=\widehat{\deg}(\widehat{c}_1(\LB,h)^{n+1}),\]
where the right-hand-side is an arithmetic intersection.
\end{proposition}
\begin{proof}
Since $N_k=O(k^n)$, by the Stirling's formula,
\[\log R_k=-\log\covol(\Lambda_k)+O(k^n\log k).\]
Since $\LB$ is ample and $c_1(\LB_{\CC},h)$ is semipositive, by the arithmetic Hilbert-Samuel theorem \cite[Theorem 1.4]{Zhang1995}, the arithmetic Euler characteristic satisfies
\[-\log\covol(\Lambda_k)=\frac{k^{n+1}}{(n+1)!}\widehat{c}_1(\LB,h)^{n+1}+o(k^{n+1}).\]
Therefore,
\[\lim_{k\to\infty}\frac{(n+1)!}{k^{n+1}}\log R_k=\widehat{c}_1(\LB,h)^{n+1}.\]
\end{proof}

\section{The Hyperplane Bundle on $\PP^n$ with Fubini-Study Metric}\label{s4}
In this section, for $n\geq1$, let us consider the example
\[\big(\PP_{\ZZ}^n,\eta_{\FS},\OO(1),h_{\FS}\big),\]
where:
\begin{itemize}
\item $\eta_{\FS}=\omega_{\FS}^n$, where $\omega_{\FS}$ is the Fubini-Study metric on $\PP^n(\CC)$. If we denote the homogeneous coordinate as $[Z_0:\cdots:Z_n]$, then
    \[\omega_{\FS}=dd^c\log\left(1+\sum_{j=1}^n|z_j|^2\right)\]
    in the affine chart $Z_i\neq0$, where $z_j=Z_j/Z_i$, $j\neq i$, $0\leq j\leq n$. Thus, under the polar coordinates,
    \[\eta_{\FS}=\frac{n!}{(2\pi)^n}\frac{\prod_{j=1}^ndu_jd\theta_j}{(1+\sum_{j=1}^nu_j)^{n+1}},\]
    where $z_j=\sqrt{u_j}e^{\ii\theta_j}$, $u_j\geq0$.

\item $h_{\FS}$ is the Fubini-Study metric on $\OO(1)$. If $s$ is a local section of $\OO(1)$, then
    \[|s([Z_0:\cdots:Z_n])|_{h_{\FS}}^2=\frac{|s([Z_0:\cdots:Z_n])|^2}{|Z_0|^2+\cdots+|Z_n|^2}.\]
    In particular, for the special section $s=Z_j$, we write
    \[p_j:=|Z_j([Z_0:\cdots:Z_n])|_{h_{\FS}}^2=\frac{|Z_j|^2}{|Z_0|^2+\cdots+|Z_n|^2}.\]
\end{itemize}
\subsection{An Explicit Computation of the Arithmetic Energy Exponent}\label{s4.1}
Let $k\geq1$. It is clear that $(\OO(1),h_{\FS})^{\otimes k}=(\OO(k),h_{\FS}^k)$. For a local section $s$ of $\OO(k)$, we have
\[|s([Z_0:\cdots:Z_n])|_{h_{\FS}^k}^2=\frac{|s([Z_0:\cdots:Z_n])|^2}{(|Z_0|^2+\cdots+|Z_n|^2)^k}.\]
In particular, if $s=Z_0^{a_0}\cdots Z_n^{a_n}$, $a_0+\cdots+a_n=k$, then
\[|Z_0^{a_0}\cdots Z_n^{a_n}([Z_0:\cdots:Z_n])|_{h_{\FS}^k}^2=p_0^{a_0}\cdots p_n^{a_n}.\]

The orthogonality and the norms of monomial sections with respect to Fubini-Study type metrics were computed by Moriwaki \cite[Proposition 1.3]{Moriwaki2011}. For completeness, we provide a direct computation in our setting.
\begin{lemma}\label{p13}
The set of $N_k={n+k\choose n}$ standard global sections $Z_0^{a_0}\cdots Z_n^{a_n}$, $a_0+\cdots+a_n=k$ form an orthogonal integral basis of the free $\ZZ$-module $\Lambda_k=H^0(\PP_{\ZZ}^n,\OO(k))$ with respect to the $L^2$-metric. Moreover,
\[q_k(Z_0^{a_0}\cdots Z_n^{a_n})=\frac{n!\prod_{j=0}^na_j!}{(n+k)!}\]
and hence,
\[\theta_k(\beta)=\prod_{a_0+\cdots+a_n=k}\left(\sum_{m\in\ZZ}\exp\left(-\beta m^2q_k(Z_0^{a_0}\cdots Z_n^{a_n})\right)\right).\]
\end{lemma}
\begin{proof}
It is well-known that the sections $Z_0^{a_0}\cdots Z_n^{a_n}$ form an integral basis of $\Lambda_k$ with $\ZZ$-rank $N_k={n+k\choose n}$, so we only need to check the orthogonality. For two monomials $Z_0^{a_0}\cdots Z_n^{a_n}$ and $Z_0^{b_0}\cdots Z_n^{b_n}$ with $(a_0,\cdots,a_n)\neq(b_0,\cdots,b_n)$ and $a_0+\cdots+a_n=b_0+\cdots+b_n=k$, there is $j$, $0\leq j\leq n$ such that $a_j\neq b_j$. Therefore, for any $\phi\in\RR$, the substitution $Z_j\mapsto e^{\ii\phi}Z_j$ implies
\begin{align*}
\langle Z_0^{a_0}\cdots Z_n^{a_n},Z_0^{b_0}\cdots Z_n^{b_n}\rangle_{L^2}&=\int_{\PP^n(\CC)}\frac{Z_0^{a_0}\cdots Z_n^{a_n}\overline{Z_0^{b_0}\cdots Z_n^{b_n}}}{(|Z_0|^2+\cdots+|Z_n|^2)^k}\eta_{\FS}\\&=\int_{\PP^n(\CC)}\frac{e^{i(a_j-b_j)\phi}Z_0^{a_0}\cdots Z_n^{a_n}\overline{Z_0^{b_0}\cdots Z_n^{b_n}}}{(|Z_0|^2+\cdots+|Z_n|^2)^k}\eta_{\FS}\\&=e^{\ii(a_j-b_j)\phi}\langle Z_0^{a_0}\cdots Z_n^{a_n},Z_0^{b_0}\cdots Z_n^{b_n}\rangle_{L^2},
\end{align*}
which means $\langle Z_0^{a_0}\cdots Z_n^{a_n},Z_0^{b_0}\cdots Z_n^{b_n}\rangle_{L^2}=0$.

Next, we compute $q_k(Z_0^{a_0}\cdots Z_n^{a_n})$. By definition,
\begin{align*}
q_k(Z_0^{a_0}\cdots Z_n^{a_n})&=\int_{\PP^n(\CC)}p_0^{a_0}\cdots p_n^{a_n}\eta_{\FS}\\
&=\frac{n!}{(2\pi)^n}\int_{\PP^n(\CC)}p_0^{a_0}\cdots p_n^{a_n}\frac{\prod_{j=1}^ndu_jd\theta_j}{(1+\sum_{j=1}^nu_j)^{n+1}}\\
&=n!\int_0^{\infty}\cdots\int_0^{\infty}p_0^{a_0}\cdots p_n^{a_n}\frac{du_1\cdots du_n}{(1+\sum_{j=1}^nu_j)^{n+1}}.
\end{align*}
Note that $p_0=\frac{1}{1+\sum_{j=1}^nu_j}$ and $p_i=\frac{u_i}{1+\sum_{j=1}^nu_j}=u_ip_0$, $1\leq i\leq n$, by substitution we obtain
\begin{align*}
q_k(Z_0^{a_0}\cdots Z_n^{a_n})&=n!\int_{p_i\geq0,p_1+\cdots+p_n\leq1}(1-(p_1+\cdots+p_n))^{a_0}p_1^{a_1}\cdots p_n^{a_n}dp_1\cdots dp_n\\&=\frac{n!\prod_{j=0}^n\Gamma(a_j+1)}{\Gamma(n+k+1)}=\frac{n!\prod_{j=0}^na_j!}{(n+k)!},
\end{align*}
by the well-known formula of the multivariate beta integral.

According to the orthogonality of the basis, one can verify the formula of $\theta_k(\beta)$ directly.
\end{proof}

With these computations in hand, one can calculate the quantity $\gamma(\OO(1),h_{\FS})$.

\begin{theorem}\label{p14}
Let $n\geq1$ be fixed, for $k\geq1$,
\[\Delta_k=\frac{n!(m!)^{n+1-b}((m+1)!)^b}{(n+k)!}\sim C_nk^{-n/2}(n+1)^{-k},\]
where $k=(n+1)m+b$, $m\geq0$, $0\leq b\leq n$ and $C_n=n!(2\pi)^{n/2}(n+1)^{-(n+1)/2}$. Hence, $e^{\gamma(\OO(1),h_{\FS})}=n+1$.
\end{theorem}
\begin{proof}
Let $Z_0^{a_0}\cdots Z_n^{a_n}$ be a monomial section, $a_0+\cdots+a_n=k$. By Lemma \ref{p13},
\[\Delta_k=\underset{a_j\geq0,a_0+\cdots+a_n=k}{\min}\frac{n!\prod_{j=0}^na_j!}{(n+k)!},\]
so our goal is find $\min(\prod_ja_j!)$. If $(a_0,\cdots,a_n)$ minimize $\prod_ja_j!$, we have $|a_i-a_j|\leq1$, $0\leq i,j\leq n$. Indeed, if there is $i<j$ such that $a_i\geq a_j+2$, then
\[\frac{a_0!\cdots(a_i-1)!\cdots(a_j+1)!\cdots a_n!}{a_0!\cdots a_i!\cdots a_j!\cdots a_n!}=\frac{(a_i-1)!(a_j+1)!}{a_i!a_j!}=\frac{a_j+1}{a_i}<1,\]
which contradicts minimality.

Write $k=(n+1)m+b$, where $0\leq b\leq n$. Since $a_j\geq0$, $a_0+\cdots+a_n=k$ and $|a_i-a_j|\leq1$, we have $a_j\in\{m,m+1\}$, so there are $n+1-b$ many $m$ and $b$ many $m+1$. This yields the formula of $\Delta_k$.

In this situation, write $a_j=\frac{k}{n+1}+\epsilon_j$, where $|\epsilon_j|\leq1$, $\epsilon_0+\cdots+\epsilon_n=0$. By the Stirling's formula, the Taylor expansion at $a_j=k/(n+1)$ implies
\[\log(a_j!)=\left(\frac{k}{n+1}+\frac{1}{2}\right)\log\frac{k}{n+1}-\frac{k}{n+1}+\frac{1}{2}\log(2\pi)+\epsilon_j\log\frac{k}{n+1}+O(k^{-1}).\]
Hence,
\[\log\left(\prod_{j=0}^na_j!\right)=\left(k+\frac{n+1}{2}\right)\log\frac{k}{n+1}-k+\frac{n+1}{2}\log(2\pi)+O(k^{-1}),\]
which means $\prod_ja_j!=(2\pi)^{(n+1)/2}(k/(n+1))^{k+(n+1)/2}e^{-k}(1+O(k^{-1}))$.
So,
\begin{align*}
\Delta_k&=\frac{n!}{k!(k+1)\cdots(k+n)}(2\pi)^{\frac{n+1}{2}}\left(\frac{k}{n+1}\right)^{k+\frac{n+1}{2}}e^{-k}(1+O(k^{-1}))\\
&\sim\frac{n!(2\pi)^{\frac{n+1}{2}}\big(\frac{k}{n+1}\big)^{k+\frac{n+1}{2}}e^{-k}}{\sqrt{2\pi k}(k/e)^kk^n}(1+O(k^{-1}))\\
&=n!(2\pi)^{n/2}(n+1)^{-(n+1)/2}k^{-n/2}(n+1)^{-k}(1+O(k^{-1})).
\end{align*}
\end{proof}

\subsection{The Critical Phase of the Partition Function}\label{s4.2}
For any Hermitian metric $h$ on $\LB$, we can rescale it by a constant to turn the arithmetic energy exponent into the critical value, because
\[\gamma(\LB,e^{\gamma}h)=-\lim_{k\to\infty}\frac{1}{k}\log\min_{0\neq s\in\Lambda_k}\int_{X(\CC)}e^{\gamma k}|s|^2_{h^{\otimes k}}\eta=\gamma(\LB,h)-\gamma,\quad\gamma\in\RR.\]

In the example $(\PP_{\ZZ}^n,\eta_{\FS},\OO(1),h_{\FS})$, according to Theorem \ref{p14}, we rescale the metric by $h'=(n+1)h_{\FS}$ and study the expansion of the critical free energy.
\begin{theorem}\label{p15}
Let $\beta>0$ be fixed. We have
\[\log\theta_k(\beta)=A_nk^{n/2}(\log k)^{n/2+1}+O((k\log k)^{n/2}),\]
where
\[A_n=\frac{V_nn^{n/2+1}}{2(n+2)(n+1)^{(n+1)/2}},\quad V_n=\frac{\pi^{n/2}}{\Gamma(1+n/2)}.\]
\end{theorem}
\begin{proof}
By Lemma \ref{p13}, under the new metric $h'$, the corresponding
\[q_k'(Z_0^{a_0}\cdots Z_n^{a_n})=(n+1)^k\frac{n!\prod_ja_j!}{(n+k)!}.\]
Let $\vartheta(t):=\sum_{m\in\ZZ}e^{-tm^2}$, we have
\[\log\theta_k(\beta)=\sum_{a_0+\cdots+a_n=k}\log\vartheta(\beta q_k'(Z_0^{a_0}\cdots Z_n^{a_n})).\]
Comparison with the Gaussian integral,
\[\log\vartheta(t)=\frac{1}{2}(-\log t)_++O(1),\quad t>0,\]
where $u_+:=\max\{u,0\}$. Moreover,
\[0\leq\log\vartheta(t)\leq\vartheta(t)-1\leq\frac{2e^{-t}}{1-e^{-t}}=O(e^{-t}),\quad t\geq1.\]
For an index $(a_0,\cdots,a_n)$, $a_0+\cdots+a_n=k$, write $x:=(a_0,\cdots,a_n)-\frac{k}{n+1}(1,\cdots,1)$ and let $r$ denote the Euclidean length of $x$. Now, $x$ belongs to the $n$-dimensional Euclidean space
\[H=\left\{x\in\RR^{n+1}:\sum_{j=0}^n x_j=0\right\}.\]
Like the proof of Theorem \ref{p14}, uniformly for $r\leq\sqrt{2(n+2)k\log k}$, apply the Stirling's formula, we then obtain the following Taylor expansion at $a_j=\frac{k}{n+1}$,
\[\log q_k'(Z_0^{a_0}\cdots Z_n^{a_n})=-\frac{n}{2}\log k+\frac{n+1}{2k}r^2+O(1).\]
Hence, if
\[W_k(x):=\left(\frac{n}{4}\log k-\frac{n+1}{4k}r^2\right)_+,\]
then
\[\log\vartheta(\beta q_k'(Z_0^{a_0}\cdots Z_n^{a_n}))=W_k(x)+O(1),\quad r\leq\sqrt{2(n+2)k\log k}.\]
There are $O((k\log k)^{n/2})$ such multi-indices, so the sum of these errors is also $O((k\log k)^{n/2})$.

We next show that the remaining terms are negligible. Let $p_j=a_j/k$, by the multinomial formula,
\[1=\left(\sum_{j=0}^n p_j\right)^k\geq\frac{k!}{\prod_{j=0}^n a_j!}\prod_{j=0}^n p_j^{a_j},\]
we have
\[q_k'(Z_0^{a_0}\cdots Z_n^{a_n})\geq c_nk^{-n}\exp\left(k\sum_{j=0}^n p_j\log((n+1)p_j)\right).\]
Since $(u\log u)''=1/u\geq1$ for $0<u\leq1$, Taylor's inequality at $u=\frac{1}{n+1}$, followed by summation, gives
\[\sum_{j=0}^n p_j\log((n+1)p_j)\geq\frac{1}{2}\sum_{j=0}^n\left(p_j-\frac{1}{n+1}\right)^2=\frac{r^2}{2k^2}.\]
Therefore $q_k'(Z_0^{a_0}\cdots Z_n^{a_n})\geq c_nk^{-n}e^{r^2/(2k)}$.

If $r>\sqrt{2(n+2)k\log k}$, this implies $q_k'(Z_0^{a_0}\cdots Z_n^{a_n})\geq c_nk^2$. Since there are $O(k^n)$ multi-indices in total, their contribution is bounded by
\[\sum_{r>\sqrt{2(n+2)k\log k}}\log\vartheta(\beta q_k'(Z_0^{a_0}\cdots Z_n^{a_n}))=O(k^ne^{-c_n\beta k^2})=o(1).\]

Define
\[\mathfrak{L}_k:=\left\{a-\frac{k}{n+1}(1,\cdots,1):a\in\ZZ^{n+1},\sum_{j=0}^n a_j=k\right\}\subseteq H.\]
Note that the support of $W_k$ is the ball of radius
\[\rho_k=\sqrt{\frac{n}{n+1}k\log k}=o(k),\]
thus every $x\in\mathfrak{L}_k$ with $W_k(x)\neq0$ corresponds to a nonnegative multi-index for sufficiently large $k$. Combining the preceding estimates, we obtain
\[\log\theta_k(\beta)=\sum_{x\in\mathfrak{L}_k}W_k(x)+O((k\log k)^{n/2}).\]

The set $\mathfrak{L}_k$ is a translate of $H\cap\ZZ^{n+1}$, whose covolume is $\sqrt{n+1}$, because the basis $e_1-e_0,\cdots,e_n-e_0$ has Gram matrix $I_n+(1)_n$, where $(1)_n$ is a matrix with all entries equal to $1$. Moreover, $W_k$ has Lipschitz constant $O(k^{-1/2}(\log k)^{1/2})$, and only $O((k\log k)^{n/2})$ fundamental cells meet its support. Comparing its value at each lattice point with its integral over the
corresponding cell therefore gives
\[\sum_{x\in\mathfrak{L}_k}W_k(x)=\frac{1}{\sqrt{n+1}}\int_HW_k(x)dx+O((k\log k)^{n/2}),\]
where $dx$ is Euclidean volume on $H$. Finally, let $V_n$ be the volume of the Euclidean unit ball,
\begin{align*}
\frac{1}{\sqrt{n+1}}\int_HW_k(x)dx&=\frac{n\log k}{4\sqrt{n+1}}\int_{r\leq\rho_k}\left(1-\frac{r^2}{\rho_k^2}\right)dx\\
&=\frac{n\log k}{4\sqrt{n+1}}\frac{2V_n\rho_k^n}{n+2}\\&=\frac{V_n n^{n/2+1}}{2(n+2)(n+1)^{(n+1)/2}}k^{n/2}(\log k)^{n/2+1}.
\end{align*}
This proves the claimed expansion.
\end{proof}


\begin{thebibliography}{00}
\bibitem[Bo21]{Bost2021} J.-B. Bost. \textit{Euclidean Lattices, Theta Invariants, and Thermodynamic Formalism}. In: Arakelov Geometry and Diophantine Applications, Lecture Notes in Mathematics, \textbf{2276}, Springer, Cham (2021), 105-211.
\bibitem[Bo20]{Bost2020} J.-B. Bost. \textit{Theta Invariants of Euclidean Lattices and Infinite-Dimensional Hermitian Vector Bundles over Arithmetic Curves}. Progress in Mathematics, \textbf{334}, Birkh\"auser, Cham (2020).
\bibitem[Cas]{Cassels1959} J. W. S. Cassels. \textit{An Introduction to the Geometry of Numbers}. Springer-Verlag, Berlin (1959).
\bibitem[Ch08]{Chen2008} H. Chen. \textit{Positive Degree and Arithmetic Bigness}. arXiv:0803.2583v3 (2008).
\bibitem[Ch10]{Chen2010} H. Chen. \textit{Convergence des Polygones de Harder-Narasimhan}. M\'emoires de la Soci\'et\'e Math\'ematique de France (N.S.), \textbf{120} (2010), vi+116 pp.
\bibitem[Eps]{Epstein1903} P. Epstein. \textit{Zur Theorie allgemeiner Zetafunctionen}. Mathematische Annalen, \textbf{56} (1903), 615-644.
\bibitem[Fek]{Fekete1923} M. Fekete. \textit{\"Uber die Verteilung der Wurzeln bei gewissen algebraischen Gleichungen mit ganzzahligen Koeffizienten}. Mathematische Zeitschrift, \textbf{17} (1923), 228-249.
\bibitem[Ha23]{Hajli2023} M. Hajli. \textit{The Theta Invariants and the Volume Function on Arithmetic Varieties}. Transactions of the American Mathematical Society, \textbf{376} (2023), 2237-2256.
\bibitem[Ha26]{Hajli2026} M. Hajli. \textit{Arithmetic Theta Invariants and Arithmetic Equilibrium Measures}. arXiv:2608.25450v1 (2026).
\bibitem[HiSi]{HindrySilverman2000} M. Hindry and J. H. Silverman. \textit{Diophantine Geometry: An Introduction}. Graduate Texts in Mathematics, \textbf{201}, Springer-Verlag, New York (2000).
\bibitem[Mo09]{Moriwaki2009} A. Moriwaki. \textit{Continuity of Volumes on Arithmetic Varieties}. Journal of Algebraic Geometry, \textbf{18} (2009), 407-457.
\bibitem[Mo11]{Moriwaki2011} A. Moriwaki. \textit{Big Arithmetic Divisors on the Projective Spaces over $\ZZ$}. Kyoto Journal of Mathematics, \textbf{51} (2011), 503-534.
\bibitem[ReSt]{RegevStephensDavidowitz2024} O. Regev and N. Stephens-Davidowitz. \textit{A Reverse Minkowski Theorem}. Annals of Mathematics, \textbf{199} (2024), 1-49.
\bibitem[Zel]{Zelditch2017} S. Zelditch. \textit{Eigenfunctions of the Laplacian on a Riemannian Manifold}. CBMS Regional Conference Series in Mathematics, \textbf{125}, American Mathematical Society, Providence, RI (2017).
\bibitem[Zha]{Zhang1995} S. Zhang. \textit{Positive Line Bundles on Arithmetic Varieties}. Journal of the American Mathematical Society, \textbf{8} (1995), 187-221.
\bibitem[Zhu]{Zhu2026} Z. Zhu. \textit{Equivalence of Canonical and Microcanonical Ensembles for Euclidean Lattices}. arXiv:2607.23526 (2026).
\end{thebibliography}
\end{document}